%% file: main.tex
\documentclass[sigplan,nonacm]{acmart}

\IfFileExists{latexml.sty}{\usepackage{latexml}}{}
\ifcsundef{iflatexml}{\newif\iflatexml}{}

\newcommand{\authorlayout}{arxiv-inline}

\iflatexml
  \renewcommand{\authorlayout}{arxiv-html}
\else
  \setcopyright{none}
\fi

\newcommand{\artname}{\textsc{SiblingAttention}}
\newcommand{\podattention}{\textsc{POD-Attention}}
\newcommand{\llmllama}[2]{Llama-#1-#2B}
\newcommand{\llmgptoss}[1]{GPT-OSS-#1B}

\newcommand{\methodone}{unified compute orchestration}

\newcommand{\methodthree}{dynamic preemptive scheduling}

\newcommand{\titlemethodone}{\csname text_titlecase_all:n\endcsname{\methodone}}
\newcommand{\titlemethodthree}{\csname text_titlecase_all:n\endcsname{\methodthree}}

\begin{document}
\title{\artname: Efficient Prefill-Decode Attention Parallelism via Tensor-Vector Specialization}

\newcommand{\jianxingnote}{Jianxing Xu contributed as a Ph.D. student at the
  University of Science and Technology of China and was also with the State Key Lab of Processors,
  Institute of Computing Technology, Chinese Academy of Sciences.}
\newcommand{\correspondingnote}{Corresponding authors
  (\href{mailto:wenyuanbo@ict.ac.cn}{wenyuanbo@ict.ac.cn}, \href{mailto:guoqi@ict.ac.cn}{guoqi@ict.ac.cn})}

\newcommand{\ustcname}{University of Science \mbox{and Technology of China}}
\newcommand{\ictname}{\mbox{State Key Lab of Processors},
  \mbox{Institute of Computing Technology}, \mbox{Chinese Academy of Sciences}}
\newcommand{\ucasname}{University of Chinese Academy of Sciences}

\makeatletter
\ifdefstring{\authorlayout}{arxiv-inline}{%
  \newcommand{\arxivauthor}[2]{%
    \author{#1}%
    \if@ACM@anonymous\else
      \g@addto@macro\addresses{\textsuperscript{#2}}%
    \fi}
  \renewcommand{\@mkauthors@iii}{%
    \gdef\@currentauthors{}
    \global\setbox\mktitle@bx=\vbox{%
      \unvbox\mktitle@bx\par\medskip
      \centering
      \def\and{\hskip .6em\relax}%
      \def\@author##1{\mbox{##1}}%
      \def\@authornotemark{\textsuperscript{,}\footnotemark}%
      \def\@@authornotemark##1{\textsuperscript{,}\footnotemark[##1]}%
      {\large\addresses\par}%
      \if@ACM@anonymous\else
        \smallskip
        {\@affiliationfont
          \textsuperscript{1}\ustcname\par
          \textsuperscript{2}\ictname\par
          \textsuperscript{3}\ucasname\par}%
      \fi
      \bigskip}}%
}{}

\ifdefstring{\authorlayout}{arxiv-blocked}{%
  \settopmatter{authorsperrow=3}
  \renewcommand{\@authorfont}{\large\normalfont}
  \renewcommand{\@affiliationfont}{\small\normalfont\let\@ACM@addtoaddress\@gobble}
  \newcommand{\arxivauthor}[2]{%
    \author{#1}%
    \ifstrequal{#2}{1,2}{%
      \affiliation{\institution{\ustcname}\city{Beijing}\country{China}}}{}%
    \affiliation{\institution{\ictname}\city{Beijing}\country{China}}%
    \ifstrequal{#2}{2,3}{%
      \affiliation{\institution{\ucasname}\city{Beijing}\country{China}}}{}}%
}{}
\makeatother

\iflatexml
  \newcommand{\jianxingmark}{\textsuperscript{*}}
  \newcommand{\correspondingmark}{\textsuperscript{\textdagger}}
  \newcommand{\firstauthornote}{\,\jianxingmark}
  \newcommand{\correspondingauthor}{\,\correspondingmark}
  \let\sharedcorrespondingauthor\correspondingauthor
  \newcommand{\paperauthor}[4][]{%
    \mbox{\href{https://orcid.org/#4}{#2}\textsuperscript{#3}#1}}
  \newcommand{\authorsep}{\quad\allowbreak}
\else
  \newcommand{\firstauthornote}{\authornote{\jianxingnote}}
  \newcommand{\correspondingauthor}{\authornote{\correspondingnote}}
  \newcommand{\sharedcorrespondingauthor}{\authornotemark[2]}
  \newcommand{\paperauthor}[4][]{%
    \arxivauthor{#2}{#3}#1%
    \orcid{#4}}
  \newcommand{\authorsep}{}
\fi
\newcommand{\firstauthorrow}{%
  \paperauthor[\firstauthornote]{Jianxing Xu}{1,2}{0000-0002-0373-411X}\authorsep
  \paperauthor[\correspondingauthor]{Yuanbo Wen}{2,3}{0000-0002-7775-2724}\authorsep
  \paperauthor{Yihan Wang}{2,3}{0009-0002-5118-8202}\authorsep
  \paperauthor{Jun Bi}{2}{0000-0001-9956-7039}}
\newcommand{\secondauthorrow}{%
  \paperauthor{Jianuo Xin}{2,3}{0009-0005-3366-3040}\authorsep
  \paperauthor{Xiyue Yu}{1,2}{0009-0005-8241-7831}\authorsep
  \paperauthor{Zidong Du}{2,3}{0000-0002-7603-4210}\authorsep
  \paperauthor[\sharedcorrespondingauthor]{Qi Guo}{2,3}{0000-0003-2530-5874}}
\iflatexml
  \author{\firstauthorrow\\\secondauthorrow}
  \affiliation{\textsuperscript{1}\ustcname\\
    \textsuperscript{2}\ictname\\
    \textsuperscript{3}\ucasname}
  \authornote{\\~\\%
    \jianxingmark\,\jianxingnote\\%
    \correspondingmark\,\correspondingnote}
\else
  \firstauthorrow\secondauthorrow
\fi

\renewcommand{\shortauthors}{Xu et al.}

\input{tex/0_abstract.tex}

\maketitle 

\input{tex/1_intro.tex}

\input{tex/2_background_motivation.tex}

\input{tex/3_method.tex}
\input{tex/4_evaluation_methodology.tex}

\begingroup
\setlength{\textfloatsep}{12pt plus 2pt minus 2pt}
\setlength{\dbltextfloatsep}{\textfloatsep}
\input{tex/5_evaluation_results.tex}
\input{tex/6_related.tex}
\AddToHookNext{build/column/before}{\raggedbottom}
\input{tex/7_conclusion.tex}
\par
\endgroup

\bibliographystyle{ACM-Reference-Format}
\bibliography{ref}

\end{document}

%% file: tex/0_abstract.tex
\begin{abstract}

The growing demand for large language models (LLMs) has intensified the need for high-throughput, multi-request inference. To improve GPU utilization, modern LLM serving systems leverage hybrid batching and chunked prefill techniques to process prefill and decode requests together. 
While such batching naturally enables joint processing of prefill and decode tokens in the model's token-wise layers, attention requires dedicated techniques to exploit prefill-decode parallelism.
Recent work, POD-Attention, enables concurrent prefill-decode attention execution within the same GPU streaming multiprocessor (SM). However, this concurrency fails to translate into effective parallelism. The primary bottleneck lies in the contention between prefill and decode attention for the tensor units (Tensor Cores), causing serialization while leaving substantial computational capacity in the vector units (CUDA Cores) underutilized.

In this paper, we propose \artname{}, an attention kernel that enables effective intra-SM prefill-decode parallelism via tensor-vector specialization. 
\artname{} specializes warpgroups within each persistent CTA to execute either prefill or decode attention, mapping their major computations to the tensor and vector units, respectively, thus mitigating compute unit contention.
Building on this, we introduce on-chip storage optimizations that reduce the memory footprints of individual warpgroups and asymmetrically allocate the register and shared memory resources, ensuring prefill-decode attention co-residency under hardware constraints.
Furthermore, we develop adaptive work-tile scheduling that allows prefill warpgroups to switch roles and atomically acquire remaining decode work tiles, alleviating workload imbalance under decode-heavy scenarios.
Evaluations on Hopper GPUs show that \artname{} achieves up to 2.07$\times$ mean speedup in prefill-decode attention over POD-Attention across diverse hybrid batch configurations, with near-optimal parallelism efficiency. When integrated into vLLM, \artname{} further improves end-to-end serving throughput by up to $15.4$\% and reduces P95 TTFT by up to $27.7$\% over \podattention{}.

\end{abstract}

%% file: tex/1_intro.tex
\section{Introduction}

Efficient large language model (LLM) serving requires high-throughput processing of many concurrent requests, each consisting of a compute-intensive prefill phase and a memory-intensive decode phase~\cite{splitwise,distserve}. To exploit the complementary nature of the two phases, modern LLM serving systems~\cite{vllm,sarathi-serve,deepspeed-fastgen} leverage hybrid batching and chunked prefill techniques~\cite{orca,sarathi} to process prefill and decode requests together within the same inference iteration. For token-wise layers (e.g., linear projections and normalization), tokens from different requests can be concatenated and processed jointly through batched kernels~\cite{orca}.

Attention, however, must preserve the sequence boundaries of individual requests~\cite{orca}, preventing the prefill and decode tokens from being processed as a single undifferentiated sequence. Consequently, hybrid batching alone does not directly enable efficient joint prefill-decode attention execution. Moreover, existing attention kernels are typically optimized separately for prefill and decode~\cite{flashattention-2,flashattention-3,flash-decoding,lean-attention,flashinfer}, causing the two computations to execute sequentially even within a hybrid batch. Recent work, \podattention{}~\cite{pod-attention}, addresses this limitation through CTA specialization and SM-aware scheduling, enabling concurrent prefill-decode attention execution within the same GPU SM. However, we observe that this concurrency fails to translate into effective parallelism, due to contention between prefill and decode attention for the tensor units (Tensor Cores). This contention arises because \podattention{} maps the GEMMs of both phases to the tensor units, serializing them while leaving the vector units (CUDA Cores) underutilized.

A tensor-vector specialized scheme presents a promising solution to this problem: prefill attention exposes abundant arithmetic intensity and can benefit from tensor-unit acceleration, whereas decode attention operates on short query sequences and can be efficiently mapped to vector units. This allows effective parallel execution of the two attention phases with minimal tensor unit contention, exploiting their complementary hardware resource demands.

However, achieving such prefill-decode attention parallelism poses several challenges. Compute-wise, prefill and decode attention each require a distinct compute mapping that maximizes their independent execution efficiency, while their shared use of vector units for softmax requires additional coordination. Storage-wise, the asymmetric on-chip storage demands of the two phases require careful management of the limited register and shared-memory resources to ensure their intra-SM co-residency. Scheduling-wise, imbalanced prefill-decode workloads can leave resources idle when one phase completes earlier than the other, necessitating adaptive workload redistribution.

In this paper, we present \artname{}, an attention kernel that enables effective intra-SM prefill-decode parallelism via tensor-vector specialization. Within each persistent CTA, \artname{} assigns dedicated warpgroups to execute prefill and decode attention through specialized tensor-vector compute mapping, while employing the decode softmax yielding technique to reduce vector unit interference. We further introduce on-chip storage optimizations that combine memory footprint reduction with asymmetric resource allocation to accommodate the distinct requirements of the two phases. Moreover, we develop adaptive work-tile scheduling that allows prefill warpgroups to dynamically switch roles and participate in the remaining decode computation, mitigating workload imbalance and improving resource utilization. Evaluations on Hopper GPUs show that \artname{} achieves up to 2.07$\times$ mean speedup in prefill-decode attention over \podattention{} across diverse hybrid batch configurations. End-to-end evaluation results also demonstrate that \artname{} improves end-to-end LLM serving throughput by up to $15.4$\% and reduces P95 TTFT by up to $27.7$\% over \podattention{}.

The main contributions are summarized as follows:

\noindent\makebox[\parindent][l]{$\bullet$}\textbf{Specialized tensor-vector compute mapping.} We propose a tensor-vector specialized execution scheme with the decode softmax yielding technique, eliminating tensor unit contention while reducing vector unit interference to enable effective intra-SM parallelism.

\noindent\makebox[\parindent][l]{$\bullet$}\textbf{Asymmetric on-chip storage optimization.} We develop memory footprint reduction and asymmetric resource allocation techniques that enable efficient prefill-decode co-residency under limited SM storage resources.

\noindent\makebox[\parindent][l]{$\bullet$}\textbf{Adaptive work-tile scheduling.} We design an atomic-based scheduling mechanism with dynamic warpgroup role switching to alleviate workload imbalance and improve resource utilization under decode-heavy scenarios.

\noindent\makebox[\parindent][l]{$\bullet$}\textbf{Extensive evaluation.} We implement \artname{} for NVIDIA Hopper GPUs and evaluate it against existing serial and parallel baselines in both kernel-level and end-to-end experiments across diverse configurations.

%% file: tex/2_background_motivation.tex
\section{Background and Motivation}%
\label{sec:background-motivation}

\subsection{Hybrid Batching and Chunked Prefill Inference}%
\label{sec:hybrid-batching-background}

Hybrid batching combines prefill and decode requests in the same iteration, while chunked prefill splits long prefill requests into chunks to limit interference with ongoing decodes~\cite{orca,deepspeed-fastgen}. A typical hybrid batch contains one $C$-token prefill chunk and multiple decode requests, each contributing one query token~\cite{sarathi-serve}. While token-wise operations process these tokens jointly, attention must preserve each request's sequence boundaries and causal dependencies~\cite{attention-is-all-you-need}. Moreover, as most attention kernels are optimized separately for the two phases, serving systems typically execute prefill and decode attention sequentially within a hybrid batch~\cite{pod-attention}.

Following the methodology of \podattention{}~\cite{pod-attention}, we profile hybrid batch inference in vLLM~\cite{vllm} on an NVIDIA H20 GPU using the \llmllama{3}{8} model~\cite{llama3}. We set the prefill chunk size to $C=1024$ and combine one prefill chunk with 64 decode requests, measuring the execution time breakdown of the iteration processing the last prefill chunk under different context lengths. At a context length of 16K, prefill and decode attention together account for $47$\% of the iteration time. This observation identifies attention as a key optimization target in long-context hybrid batch inference.

\begin{figure}[t]
  \centering
  \includegraphics[width=\columnwidth]{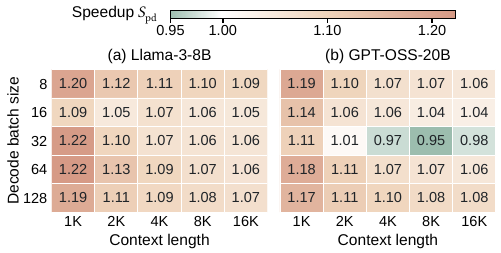}
  \caption{Parallel speedups of \podattention{} on H20 with one $C=1024$ prefill chunk with varying context length and decode batch size. A speedup of $1\times$ indicates serial execution.}%
  \label{fig:pod-parallel-speedup}
  \Description{Two heatmaps show speedup by decode batch size and context length
    for the \llmllama{3}{8} and \llmgptoss{20} attention settings. Most speedups are close
    to one, and three \llmgptoss{20} configurations are slower than serial execution.}
  \vspace{-8pt}
\end{figure}

\subsection{\podattention{}'s Concurrency\textendash{}Parallelism Gap}%
\label{sec:pod-motivation}

\podattention{} facilitates concurrent prefill-decode attention execution by horizontally stitching existing kernels for the two phases. It specializes CTAs for prefill and decode and uses SM-aware CTA scheduling to co-locate them on the same SM, allowing prefill and decode attention to execute concurrently without mixing their independent attention sequences. However, we observe that this concurrency does not translate into effective parallelism, due to compute unit contention and inefficient on-chip storage allocation, which we analyze below.

\paragraph{Limited parallelism.}
We first quantify how much of \podattention{}'s concurrency translates into actual parallelism on the H20 GPU. Following the attention settings of \llmllama{3}{8} and \llmgptoss{20}~\cite{gpt-oss}, we use the FP16-FP32 precision\footnote{FP16 Q/K/V inputs and outputs with FP32 accumulation.}, use a single prefill chunk of $C=1024$ tokens, and vary the decode batch size and context length. For each hybrid batch configuration, we measure the joint execution time $t_{\mathrm{pd}}$ of \podattention{}, along with the execution times $t_{\mathrm{p}}$ and $t_{\mathrm{d}}$ when running only the prefill or decode path, respectively. We define the prefill-decode parallel speedup as
\begin{equation}
  S_{\mathrm{pd}} =
  \frac{t_{\mathrm p}+t_{\mathrm d}}{t_{\mathrm{pd}}}.
  \label{eq:pod-parallel-speedup}
\end{equation}
Here, $S_{\mathrm{pd}}=1$ corresponds to serial execution, and $S_{\mathrm{pd}}$ approaches 2 under perfect overlap of balanced phases.
However, as shown in Fig.~\ref{fig:pod-parallel-speedup}, the geometric-mean $S_{\mathrm{pd}}$ of \podattention{} is only $1.09\times$ across the evaluated configurations; $70\%$ of them achieve less than $1.1\times$, and some even fall below $1\times$, i.e., slower than serial execution. These results suggest that this concurrency yields only near-serial performance.

\begin{figure}[t]
  \centering
  \includegraphics[width=\columnwidth]{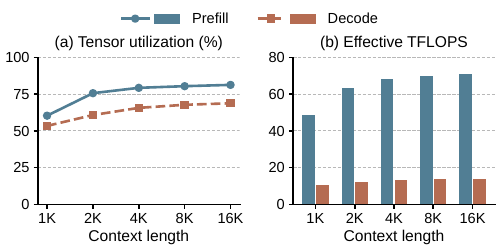}
  \caption{Tensor unit utilization and effective attention throughput of \podattention{} on H20
    with \llmllama{3}{8} attention settings, measured separately for prefill and decode.}%
  \label{fig:pod-tensor-utilization}
  \Description{From 1K to 16K context tokens, tensor unit utilization rises for
    both phases, reaching 81.3 percent for prefill and 68.8 percent for decode.
    Effective throughput reaches 70.9 TFLOPS for prefill but only 13.9 for decode.}
  \vspace{-7pt}
\end{figure}

\paragraph{Contention for tensor units.}
One key factor limiting \podattention{}'s effectiveness is the compute mapping of the two phases: both prefill and decode attention execute the $QK^{\top}$ and $PV$ GEMMs on the tensor units. To characterize their compute demands, we profile each phase separately under the \llmllama{3}{8} attention settings, with a single $C=1024$ prefill chunk and a decode batch size of $64$, while varying the context length. As shown in Fig.~\ref{fig:pod-tensor-utilization}, when run in isolation, prefill and decode reach tensor unit utilization of 81.3\% and 68.8\%, respectively. As their combined demand far exceeds the tensor unit capacity, the two phases inevitably contend for the tensor units when co-located on the same SM, serializing their execution. Moreover, the high tensor unit utilization of decode does not translate into useful computation: decode achieves at most $13.9$ effective TFLOPS, compared with up to $70.9$ effective TFLOPS for prefill. The short decode query sequence cannot provide enough rows to fill the tensor unit matrix operand, wasting much of the tensor execution capacity that could otherwise serve prefill. This motivates \artname{} to map decode attention to the vector units instead, reserving tensor units for prefill.

\paragraph{Redundant on-chip storage allocation.}
Prefill and decode attention have asymmetric register and shared memory demands. In \podattention{}, CTA specialization occurs within a single kernel: the shared memory size per CTA is fixed at kernel launch, and the static register allocation per thread must accommodate the more demanding prefill path. Consequently, all CTAs receive the same on-chip storage allocation regardless of their roles. As shown in Table~\ref{tab:pod-storage-allocation} for the \llmllama{3}{8} attention settings, where each CTA consists of 128 threads (i.e., one warpgroup), decode CTAs are thus allocated more shared memory and registers than their demands. With this redundancy, an SM's on-chip storage accommodates only one prefill CTA and one decode CTA, limiting residency and resource utilization of the SM.

\begin{table}[t]
  \centering
  \caption{Per-CTA on-chip storage demand and allocation of \podattention{}
    on H20. This allocation admits only
    one prefill and one decode CTA per SM.}
  \label{tab:pod-storage-allocation}
  \small
  \setlength{\tabcolsep}{4pt}
  \scalebox{0.95}{%
    \begin{tabular}{lrrrr}
      \toprule
       & \multicolumn{2}{c}{Shared memory (KiB)}
       & \multicolumn{2}{c}{Registers} \\
      \cmidrule(lr){2-3}\cmidrule(l){4-5}
      CTA role & Demand & Alloc. & Demand & Alloc. \\
      \midrule
      Prefill & 96 & 96 & $\sim$248 & 256 \\
      Decode  & 65 & 96 & $\sim$160 & 256 \\
      \bottomrule
    \end{tabular}%
  }
  \vspace{-14pt}
\end{table}

In summary, \podattention{}'s CTA-specialized method achieves intra-SM concurrency but remains constrained by tensor unit contention and symmetric storage allocation. They motivate \artname{} to shift prefill-decode specialization from CTAs to warpgroups within a persistent CTA on each SM. This finer-grained execution paradigm lays the foundation for specialized tensor-vector compute mapping and asymmetric on-chip storage allocation, enabling effective intra-SM prefill-decode attention parallelism.

%% file: tex/3_method.tex
\section{Overview of \artname{}}%
\label{sec:method-overview}

\begin{figure}[t]
  \centering
  \includegraphics[width=\columnwidth]{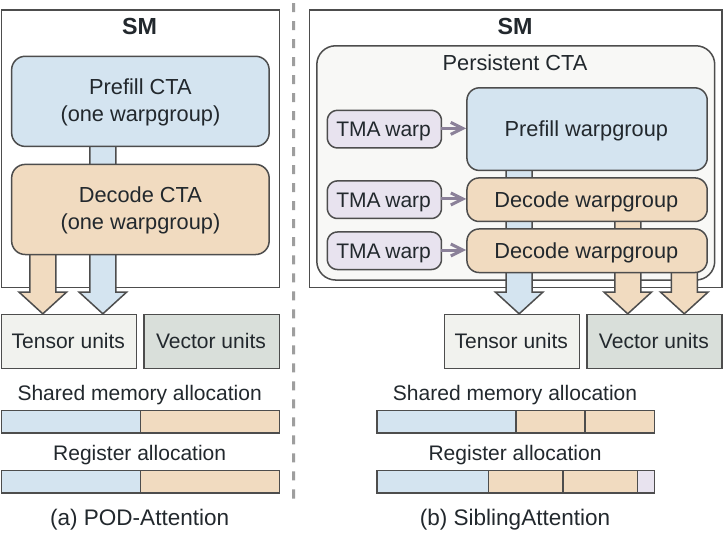}

  \vspace{-5pt}
  \caption{Comparison of prefill-decode attention execution paradigms.
    (a) \podattention{} specializes separate CTAs and co-locates them on an SM\@.
    (b) \artname{} specializes warpgroups within one persistent CTA per SM,
    enabling complementary compute mapping and asymmetric on-chip storage allocation.}%
  \label{fig:method-overview}
  \Description{Two SM diagrams. In (a), POD-Attention places a prefill CTA and a
    decode CTA on an SM\@; both map to the tensor units, and shared memory and
    registers are split evenly between them. In (b), SiblingAttention places one
    persistent CTA on the SM, containing a prefill warpgroup and two decode
    warpgroups, each paired with a TMA warp; the prefill warpgroup maps to the
    tensor units and the decode warpgroups to the vector units, and the prefill
    warpgroup receives larger shares of shared memory and registers.}
  \vspace{-7pt}
\end{figure}

\artname{} is a novel persistent attention kernel that achieves prefill-decode attention parallelism within each GPU SM via tensor-vector specialization. \artname{}'s central design choice is to shift prefill-decode specialization from CTAs to warpgroups. As illustrated in Fig.~\ref{fig:method-overview}(a), \podattention{} specializes separate prefill and decode CTAs and co-locates them on an SM through SM-aware CTA scheduling. By contrast, as shown in Fig.~\ref{fig:method-overview}(b), \artname{} employs one persistent CTA per SM~\cite{persistent-threads}, consolidating on-chip resource management across its warpgroups. Each warpgroup, paired with a TMA warp that stages its input tiles through shared memory~\cite{cudadma}, independently processes prefill or decode attention work tiles in parallel.

This warpgroup-specialized paradigm enables three complementary techniques. First, prefill warpgroups execute GEMMs on the tensor units, whereas decode warpgroups execute entirely on the vector units, thereby eliminating tensor unit contention. Second, the persistent CTA manages the SM's on-chip storage as a common pool, allowing asymmetric allocation of the shared memory and registers to prefill and decode warpgroups. Third, warpgroup roles need not remain fixed throughout the kernel: a prefill warpgroup that exhausts its prefill work can switch to the decode role\footnote{In \artname{}, prefill attention requires more shared memory and registers than decode, so a prefill warpgroup can switch to decode using its existing allocation. The reverse switch may incur significant overhead.} and atomically claim the remaining decode work tiles. The following sections describe the compute, storage, and scheduling techniques built on this paradigm.

\vspace{-5pt}
\section{Tensor-Vector Compute Mapping}%
\label{sec:method-compute}

\artname{} maps prefill attention GEMMs to the tensor units and the entire decode attention computation to the vector units, thereby eliminating the tensor unit contention between prefill and decode observed in \podattention{}. In addition, \artname{} employs decode softmax yielding to mitigate vector unit interference between prefill softmax and decode attention.

\vspace{-3pt}
\subsection{Phase-Specialized Compute Mapping}
\label{sec:method-mapping}

\paragraph{Prefill on tensor units.}
On Hopper GPUs, \artname{}'s prefill attention computation builds on the design of FlashAttention-3~\cite{flashattention-3}. Concretely, a prefill warpgroup processes an attention row block using a query ($Q$) tile while iterating over the corresponding key ($K$) and value ($V$) tiles. The $QK^\top$ and $PV$ GEMMs are mapped to Hopper WGMMA instructions~\cite{hopper-whitepaper,nvidia-ptx-isa}, exploiting the large query dimension and high arithmetic intensity of the prefill phase. The intervening online softmax operations, including row-wise reductions, exponentiation, and output rescaling, are performed on the vector units. When multiple prefill warpgroups are active, they process different $Q$ tiles while sharing the same $K$ and $V$ tiles staged by a designated TMA warp, reducing redundant memory transfers.

\paragraph{Decode on vector units.}
Unlike prefill, decode attention typically involves only one query token per request, making tensor unit GEMMs inefficient due to the padding required by their matrix tile shapes. \artname{} therefore executes decode attention entirely on the vector units using a warp-parallel mapping. Each decode warpgroup distributes $K$ and $V$ positions across its warps, while the lanes within each warp cooperatively compute $QK^\top$ dot products along the head dimension using vector multiply-accumulate instructions (e.g., \texttt{HFMA2}) and cross-lane reductions. The resulting scores are processed by online softmax and used to accumulate weighted $V$ vectors, with cross-warp partial results combined through shared memory when necessary. This mapping avoids padded tensor-unit computation and leaves the tensor units available for prefill GEMMs.

\begin{figure}[t]
  \centering
  \includegraphics[width=\columnwidth]{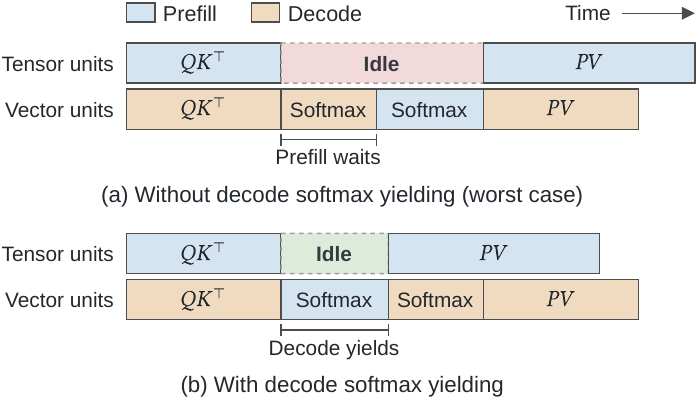}

  \vspace{-3pt}
  \caption{Comparison of prefill-decode attention timelines\@.
  (a) Decode softmax runs first, leaving the tensor units idle while prefill waits.
  (b) Decode yields to prefill softmax, allowing the prefill $PV$ GEMM to start
  earlier and overlap with the resumed decode softmax.}%
  \label{fig:method-decode-yield}
  \Description{Two timelines show the same operations on a common time scale.
    Both start with prefill and decode computing their respective query-key
    products on tensor and vector units. Without yielding, the vector units
    run decode softmax before prefill softmax. Yielding reverses this order:
    the tensor units start the prefill value product as soon as decode resumes
    on the vector units.}
  \vspace{-16pt}
\end{figure}

\vspace{11pt}
\subsection{Decode Softmax Yielding}%
\label{sec:method-compute-yield}

Despite eliminating tensor unit contention, the two phases may still interfere on the vector units, as prefill attention performs softmax in parallel with decode attention. In prefill, softmax lies on the dependency path between the $QK^\top$ and $PV$ GEMMs. Interference from concurrent decode computation can therefore delay prefill softmax and postpone the subsequent $PV$ GEMM. Such delays are particularly costly, as they can leave the high-throughput tensor units underutilized and reduce opportunities to overlap prefill's $PV$ GEMM with decode's vector computation.

To mitigate this interference, \artname{} introduces the decode softmax yielding technique, a lightweight coordination mechanism that prioritizes prefill softmax execution. Specifically, prefill warpgroups indicate their ongoing softmax execution through lightweight shared memory flags. Before entering its own softmax stage, a decode warpgroup opportunistically checks whether prefill softmax is active. If prefill softmax is active, the decode warpgroup temporarily yields using the \texttt{nanosleep} instruction~\cite{nvidia-ptx-isa}. This mechanism incurs only ordinary shared memory writes on the prefill path and conditional flag checks at decode softmax boundaries, minimizing coordination overhead. As illustrated in Fig.~\ref{fig:method-decode-yield}, by allowing prefill softmax to progress with less interference, decode softmax yielding enables prefill attention to advance sooner to its subsequent $PV$ GEMM, which can then execute concurrently with the resumed vector computation of decode attention.

\section{Asymmetric Storage Optimization}%
\label{sec:method-storage}

To facilitate effective prefill-decode attention parallelism, multiple prefill and decode warpgroups must co-reside on the same SM within a single persistent CTA. However, their combined register and shared memory requirements can exceed the SM's on-chip storage capacity, and the two phases exhibit substantially different resource demands. To address these challenges, \artname{} combines footprint reduction with asymmetric resource allocation to enable co-residency and accommodate more warpgroups.

\subsection{On-Chip Storage Footprint Reduction}%
\label{sec:method-storage-footprint}

\paragraph{Reduced-precision accumulators.}
The prefill attention score $S$ and output $O$ tiles are among the largest consumers of registers. Instead of retaining GEMM accumulators in FP32 as in FlashAttention-3~\cite{flashattention-3}, \artname{} uses FP16 accumulation for the prefill attention GEMMs, storing the results in packed 16-bit representations. This nearly halves the registers required for the $S$ and $O$ tiles, leaving more capacity for co-resident warpgroups. To preserve numerical stability, key softmax operations including exponentiation and row-sum reduction are performed in FP32. We quantify the resulting numerical accuracy tradeoff in Section~\ref{sec:eval-results}.

\paragraph{Shared memory reuse between $Q$ and $V$.}
To reduce the shared memory footprint for increased warpgroup residency, \artname{} transfers the loaded query tile from shared memory ($sQ$) into registers ($rQ$) before the main attention loop, using $rQ$ as the register-sourced operand of subsequent WGMMA operations. Since $sQ$ is no longer needed afterward, its shared memory region can be reused for $sV$, reducing the combined storage requirement from approximately $\operatorname{size}(sQ)+\operatorname{size}(sV)$ to $\max(\operatorname{size}(sQ),\operatorname{size}(sV))$. The reduced-precision accumulator technique introduced above further offsets the additional register demand of $rQ$.

\subsection{Asymmetric Resource Allocation}
\label{sec:method-storage-allocation}

\paragraph{Pooled shared memory allocation.}
In \artname{}, a persistent CTA manages a single shared memory allocation, and further partitions its regions among warpgroups at kernel initialization time. Unlike \podattention{}, where separate prefill and decode CTAs are subject to uniform per-CTA shared memory allocation, \artname{} allows the two phases to reserve different amounts of shared memory according to their respective demands. This CTA-wide pooling reduces redundant storage allocation and accommodates the asymmetric shared memory demands of prefill and decode attention.

\paragraph{Dynamic register redistribution.}
While shared memory pooling enables flexible allocation across warpgroups, register capacity must also be carefully distributed to accommodate their distinct computational requirements. Hopper GPUs support warpgroup-level register redistribution through \texttt{setmaxnreg} instructions~\cite{nvidia-ptx-isa}. By leveraging this mechanism, \artname{} releases registers from TMA warps and  redistributes the available capacity among computing warpgroups according to their roles. Together with shared memory pooling, this asymmetric allocation allows more prefill and decode warpgroups to co-reside within the SM's on-chip storage limits.

\begin{figure}[t]
  \centering
  \includegraphics[width=\columnwidth]{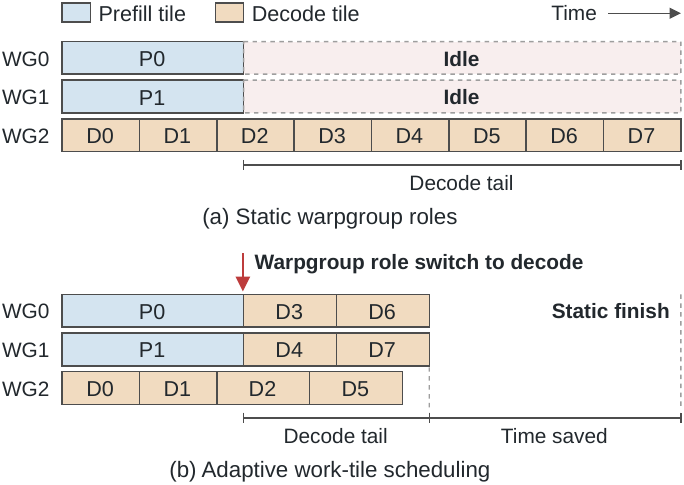}
  \caption{Comparison of the two schedules for the same work tiles from a hybrid batch in a 3-warpgroup (WG) CTA. (a) With static warpgroup roles, WG2 drains all decode tiles alone.
    (b) WG0 and WG1 atomically claim unassigned decode tiles after completing prefill tiles, shortening the decode tail.}%
  \label{fig:method-role-switch}
  \Description{Two timelines show three warpgroups. In both, WG0 and WG1
    finish their prefill tiles during WG2's third decode tile, D2.
    With static roles they then sit idle while WG2 finishes D2 through D7.
    With adaptive scheduling WG0 takes D3 and D6, WG1 takes D4 and D7,
    and WG2 finishes D2 and takes D5. All eight decode tiles finish earlier
    as a group, without interrupting D2.}
\end{figure}

\section{Adaptive Work-Tile Scheduling}%
\label{sec:method-scheduling}

In multi-request LLM serving, each request undergoes one prefill phase but may undergo many decode iterations~\cite{burstgpt,mooncake}. Consequently, a hybrid batch can contain a small number of prefill requests alongside many ongoing decode requests~\cite{nanoflow,pod-attention}. With static warpgroup role assignment, this workload imbalance can cause prefill warpgroups to finish their assigned tiles earlier, leaving them idle while decode warpgroups continue draining the remaining decode tiles. This decode tail prolongs the overall kernel execution time and causes hardware resource underutilization.

Since decode attention is typically memory bound~\cite{lean-attention}, increasing the number of concurrently processed decode tiles can expose more memory-level parallelism and improve bandwidth utilization during the tail. To exploit this opportunity, \artname{} introduces adaptive work-tile scheduling that combines atomic work-tile acquisition with dynamic warpgroup role switching. This method allows prefill warpgroups to switch to the decode role upon exhausting their assigned prefill tiles and participate in the remaining decode computation, thereby increasing decode concurrency and shortening the overall kernel execution time.

\subsection{Atomic Work-Tile Acquisition}%
\label{sec:method-scheduling-atomic}

To support dynamic warpgroup role switching, \artname{} first enables atomic acquisition of decode tiles. Concretely, \artname{} divides decode attention into independent work tiles and maintains an atomic counter in the GPU global memory to track the next unclaimed tile. Whenever a warpgroup enters the decode scheduling loop, it atomically fetches and increments the counter to acquire a unique tile index and processes the corresponding tile. This tile-granular scheduling mechanism allows newly converted decode warpgroups to acquire outstanding work without requiring explicit global redistribution of the tiles.

\subsection{Dynamic Warpgroup Role Switching}%
\label{sec:method-scheduling-switch}

When a prefill warpgroup exhausts its assigned prefill tiles, \artname{} allows it to switch to the decode role instead of remaining idle. The converted warpgroup adopts the vector-only decode compute mapping, and its associated TMA warp begins staging decode inputs. It then enters the same atomic work-tile acquisition loop as the original decode warpgroups, allowing additional decode tiles to be processed concurrently. Since this role switching only occurs at tile boundaries, it does not interrupt ongoing tile computation or require additional CTA launches.

Figure~\ref{fig:method-role-switch} illustrates adaptive scheduling under a decode-heavy workload. Under static role assignment, prefill warpgroups remain idle after completing their work while the original decode warpgroups continue processing the decode tail. With the proposed scheduling mechanism, the prefill warpgroups instead join the decode execution and acquire additional decode tiles, shortening the decode tail draining time and the overall kernel time.

%% file: tex/4_evaluation_methodology.tex
\section{Evaluation Methodology}%
\label{sec:eval-method}

\subsection{Implementation and Evaluation Platforms}
\label{sec:eval-platforms}

We implement \artname{} in approximately 19,000 lines of Python using NVIDIA CuTe DSL~\cite{nvidia-cute-dsl}. Rather than developing a monolithic attention kernel, we first develop independently executable warpgroup-level device functions for prefill and decode attention, each incorporating its specialized compute mapping. We then compose them into a persistent CTA with parallel coordination, asymmetric on-chip storage allocation, and adaptive work-tile scheduling to form the complete \artname{} kernel. To evaluate the practical benefits of \artname{} in LLM serving, we further integrate it into vLLM V1~\cite{vllm} as an attention backend for hybrid batch attention computation.

We evaluate \artname{} on two NVIDIA Hopper GPUs: (1) H20 96GB SXM5~\cite{nvidia-h20-vgpu}, and (2) H100 80GB PCIe. Despite sharing the same \texttt{SM90} architecture, these GPUs exhibit substantially different compute and memory bandwidth characteristics. Specifically, the H20 has approximately twice the memory bandwidth of the H100 PCIe (4.0 vs. 2.0 TB/s), but its tensor compute throughput is significantly lower~\cite{heterogeneity-at-hyperscale,hopper-whitepaper}. Given its higher memory bandwidth and widespread use in LLM inference serving~\cite{aegaeon}, we select the H20 GPU as our primary evaluation platform.

\subsection{Evaluation Design}
\label{sec:eval-design}

To comprehensively evaluate the performance and numerical accuracy of \artname{}, we conduct six evaluations in two categories.

\begin{table}[t]
\centering
\caption{Attention settings of the models used in evaluation. The GQA ratio is the number of query heads per KV head~\cite{gqa}.}
\label{tab:eval-attention-settings}
\small
\setlength{\tabcolsep}{3pt}
\begin{tabular}{lcccc}
\toprule
Model & Head dim. & Q heads & KV heads & GQA ratio \\
\midrule
Llama-3-8B~\cite{llama3}   & 128 & 32 & 8  & 4 \\
\llmgptoss{20}~\cite{gpt-oss} & 64  & 64 & 8  & 8 \\
Llama-2-7B~\cite{llama2}   & 128 & 32 & 32 & 1 \\
Qwen3-1.7B~\cite{qwen3}    & 128 & 16 & 8  & 2 \\
\bottomrule
\end{tabular}
\end{table}

\textbf{Performance.}
We first evaluate the hybrid batch attention performance of \artname{} against existing serial and parallel attention methods. We use FP16 inputs under the attention settings of Llama-3-8B and \llmgptoss{20}, summarized in Table~\ref{tab:eval-attention-settings}. Each hybrid batch configuration consists of one prefill chunk of $C$ tokens, $N$ decode requests, and a shared context length $L$. We fix $C=1024$ and use two experimental settings: (1) varying $L$ with $N=64$, and (2) varying $N$ with $L=16384$. We measure the hybrid batch causal attention execution latency on both GPUs to assess the performance improvements over existing methods.

We then evaluate the prefill-decode parallel speedup and efficiency of \artname{} against \podattention{} on H20. Using the same two model attention settings, we fix $N=64$ and vary the context length. The parallel speedup follows Eq.~\eqref{eq:pod-parallel-speedup}, and the parallel efficiency is defined as:
\begin{equation}
\label{eq:eval-parallel-efficiency}
\mathrm{Efficiency}_{\mathrm{pd}} =
\frac{\max(t_{\mathrm{p}},t_{\mathrm{d}})}{t_{\mathrm{pd}}},
\end{equation}
where $t_{\mathrm{pd}}$ denotes the hybrid batch attention execution time, while $t_{\mathrm{p}}$ and $t_{\mathrm{d}}$ are measured by executing the corresponding prefill and decode components independently within each implementation. These metrics quantify the benefits of concurrent execution and its effectiveness relative to the longer standalone attention phase.

We further evaluate the utilization of tensor and vector units and the effective arithmetic throughput of \artname{} against \podattention{} on the H20 GPU. We measure the compute unit utilization using NVIDIA Nsight Compute~\cite{nvidia-nsight-compute} and calculate the effective arithmetic throughput of each phase as the ratio of its useful arithmetic operations to the joint attention execution time. These metrics allow us to assess how effectively \artname{} exploits complementary tensor and vector computing resources while mitigating compute unit contention.

We also conduct an ablation study to quantify the contributions of the proposed coordination and scheduling techniques. To examine their effectiveness under decode-heavy workloads, we fix $C=128$ and $N=128$ while varying $L$ from 1K to 16K on H20 under the same two model attention settings. We consider three incremental variants: (1) \texttt{TV}, the basic tensor-vector parallel implementation with static warpgroup roles; (2) \texttt{TV+Yield}, which additionally enables decode softmax yielding; and (3) \texttt{TV+Yield+Sched}, which further enables adaptive work-tile scheduling and represents the complete \artname{} implementation. All variants employ the same phase-specialized compute mapping and storage optimizations, allowing us to assess the incremental performance contributions of the two techniques.

Finally, we evaluate the end-to-end serving performance of \artname{} in vLLM V1 on a single H20 GPU using the \llmllama{3}{8} and \llmgptoss{20} models. We set the per-iteration token budget to $1024$ and use a KV cache page size of $64$ tokens. We consider two representative workloads: the arXiv Summarization trace from the vAttention repository~\cite{vattention} that is also used in \podattention{}'s evaluation~\cite{pod-attention}, and the Tool and Agent trace released by Mooncake~\cite{mooncake}, both replayed at $1\times$ speed. To isolate the performance contribution of hybrid batch attention, we use FlashAttention-3 for prefill-only and decode-only batches, and vary the attention backend for hybrid batches among \artname{} and the baselines. We measure the output token throughput (tokens/s, TPS), P95 time to first token (TTFT), and P95 time per output token (TPOT).

\textbf{Numerical Accuracy.}
We evaluate the numerical accuracy of \artname{} under the four model attention settings summarized in Table~\ref{tab:eval-attention-settings}, covering different head dimensions and GQA ratios. Using the H20 GPU, we fix one prefill chunk of $C=1024$ tokens and $N=64$ decode requests while varying the context length. We generate random FP16 inputs $Q$, $K$, and $V$ by independently sampling from the distribution $\mathcal{N}(0,1) +
\mathcal{N}(0,100)\cdot\mathrm{Bernoulli}(10^{-3})$,
which incorporates occasional large outliers to approximate real LLM activations~\cite{flashattention-3,llm-int8}. We use FlashAttention-3 as the reference implementation and measure the root-mean-square error (RMSE) of the resulting attention outputs separately for prefill and decode, assessing the numerical impact of the reduced-precision accumulation technique.

\subsection{Comparison Baselines}
\label{sec:eval-baselines}

We compare \artname{} against three representative attention implementations, consisting of two serial baselines and one parallel baseline. Specifically, the baselines include:
(1) \textbf{FlashAttention-3:} A highly optimized fused attention implementation for Hopper GPUs~\cite{flashattention-3}, representing a general-purpose serial baseline;
(2) \textbf{FlashInfer:} A high-performance attention kernel library designed for LLM inference serving~\cite{flashinfer}, providing separately optimized prefill and decode attention kernels;
(3) \textbf{\podattention{}:} A state-of-the-art parallel attention kernel that enables concurrent prefill and decode attention execution through CTA specialization and SM-aware scheduling~\cite{pod-attention}. We use the \podattention{} implementation in FlashInfer for our evaluation.

%% file: tex/5_evaluation_results.tex
\AddToHookNext{build/column/before}{\raggedbottom}
\section{Experimental Results}%
\label{sec:eval-results}

\begin{figure*}[t]
  \centering
  \captionsetup{skip=9pt}
  \includegraphics[width=\textwidth]{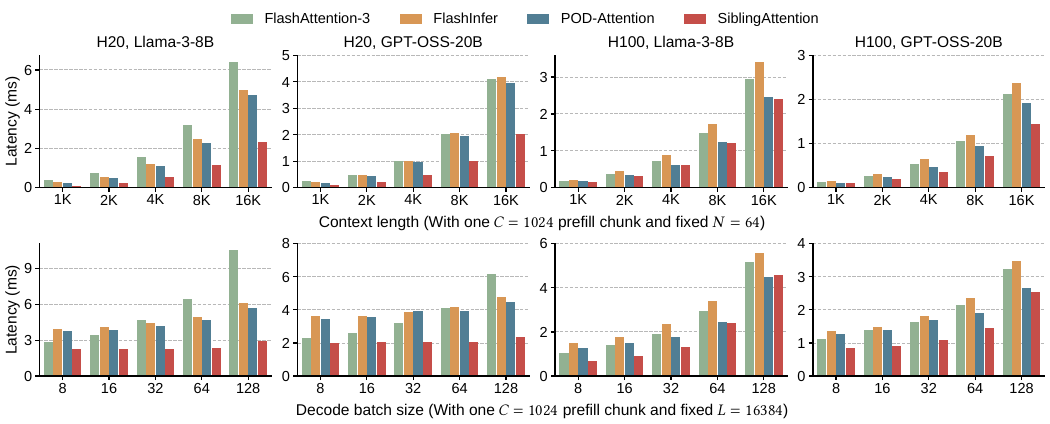}
  \caption{Hybrid batch attention execution latency of \artname{} and the baselines on the H20 and H100 GPUs across model attention settings and hybrid batch configurations. Lower is better.}
  \label{fig:eval-latency}
  \Description{Eight grouped bar charts compare FlashAttention-3, FlashInfer, POD-Attention, and SiblingAttention. The columns show Llama-3-8B and GPT-OSS-20B on H20, then the same models on H100. The top row varies context length from 1K to 16K with 64 decode requests. The bottom row varies the decode batch size from 8 to 128 at a 16K context length.}
\end{figure*}

\subsection{Hybrid Batch Attention Latency}%
\label{sec:eval-latency}

\setlength{\parskip}{0pt plus 2pt}
Results in Fig.~\ref{fig:eval-latency} show that \artname{} outperforms the existing serial and parallel attention methods in nearly all tested hybrid batch configurations. Across different combinations of GPUs, model attention settings, and experimental settings, \artname{} achieves geometric mean speedups ranging from 1.18$\times$ to 3.03$\times$ over FlashAttention-3, and from 1.39$\times$ to 2.28$\times$ over FlashInfer. Compared to \podattention{}, \artname{} achieves geometric mean speedups of 1.82--2.07$\times$ on H20 and 1.04--1.38$\times$ on H100, demonstrating its effectiveness in accelerating prefill-decode attention beyond existing parallel methods.

We make the following observations:
(1) \textbf{Context length}. With fixed prefill chunk and decode batch sizes, the computational workload and memory traffic of both attention phases scale approximately linearly with context length. Thus, the speedups of \artname{} remain relatively stable across context lengths.
(2) \textbf{Decode batch size and GPU}. As the decode batch size increases, hybrid batch attention becomes increasingly memory intensive. On the H20 GPU with abundant memory bandwidth, \artname{} maintains nearly constant execution latency across a wide range of decode batch sizes, demonstrating its ability to accommodate increasing decode workloads through effective prefill-decode parallelism. On the H100, however, the lower memory bandwidth increasingly limits this parallelism as the decode workload grows, leading to increased execution latency and diminishing speedups.
(3) \textbf{Model attention settings}. As shown in Table~\ref{tab:eval-attention-settings}, the attention settings of \llmllama{3}{8} exhibit a smaller GQA ratio and a larger head dimension than those of \llmgptoss{20}, resulting in a more memory-intensive attention workload. Consequently, particularly on the more bandwidth-constrained H100 GPU, \artname{} achieves more pronounced speedups under the attention settings of \llmgptoss{20}.

\begin{figure}[t]
  \centering
  \captionsetup{skip=9pt}
  \includegraphics[width=\columnwidth]{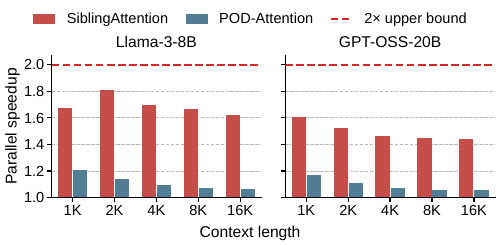}
  \caption{Prefill-decode parallel speedup of \artname{} and \podattention{} on H20. The y-axis starts at the serial baseline of \(1\times\).}%
  \label{fig:eval-parallel-speedup}
  \Description{Two grouped bar charts show parallel speedup for \llmllama{3}{8} and GPT-OSS-20B across five context lengths. A red dashed line marks the twofold upper bound for fully overlapping phases of equal duration. SiblingAttention achieves higher speedup than POD-Attention at every length for both models.}
\end{figure}

\subsection{Prefill-Decode Parallel Speedup and Efficiency}%
\label{sec:eval-parallelism}

\begin{figure}[t]
  \centering
  \captionsetup{skip=9pt}
  \includegraphics[width=\columnwidth]{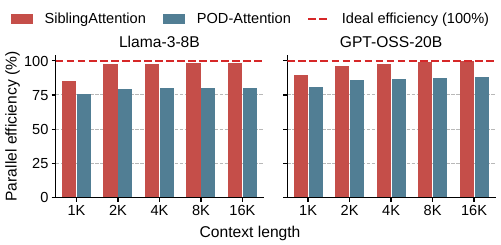}
  \caption{Prefill-decode parallel efficiency of \artname{} and \podattention{} on H20. At 100\%, joint execution takes as long as the slower standalone phase.}%
  \label{fig:eval-parallel-efficiency}
  \Description{Two grouped bar charts show parallel efficiency for \llmllama{3}{8} and GPT-OSS-20B. A red dashed line marks the theoretical optimum at 100 percent. SiblingAttention has higher efficiency than POD-Attention for both models at each context length from 1K to 16K.}
\end{figure}

Results in Fig.~\ref{fig:eval-parallel-speedup} demonstrate that \artname{} consistently achieves substantially higher parallel speedups than \podattention{} across all tested hybrid batch configurations. Under the attention settings of \llmllama{3}{8} and \llmgptoss{20}, \artname{} achieves geometric mean parallel speedups of 1.69$\times$ and 1.49$\times$, respectively, compared with $1.11\times$ and $1.09\times$ for \podattention{}. Furthermore, as shown in Fig.~\ref{fig:eval-parallel-efficiency}, \artname{} achieves mean parallel efficiencies of 95.3\% and 96.3\%, respectively, compared with $78.9$\% and $85.6$\% for \podattention{}. These results show that \artname{} achieves effective intra-SM prefill-decode attention parallelism, approaching ideal overlap in contrast to the near-serial execution of \podattention{}.

\enlargethispage{-6pt}

It's worth noting that according to Eq.~\eqref{eq:pod-parallel-speedup}, the theoretical parallel speedup of $2\times$ is attainable through perfect overlap only when the two phases have equal standalone execution times. With imbalanced phase execution times, even perfect overlap yields a lower parallel speedup. Parallel efficiency therefore provides a complementary metric for assessing how effectively each method exploits the available parallelism. For example, under the attention settings of \llmgptoss{20} at a 16K context length, the standalone execution times imply a maximum parallel speedup of $1.45\times$, while \artname{} achieves $1.44\times$ with $99.5$\% parallel efficiency. This indicates that \artname{} captures nearly all the available prefill-decode overlap despite the imbalanced standalone execution times of the two phases.

\subsection{Compute Unit Utilization and Throughput}%
\label{sec:eval-pd-utilization}
\enlargethispage{-6pt}

\begin{figure}[t]
  \centering
  \includegraphics[width=\columnwidth]{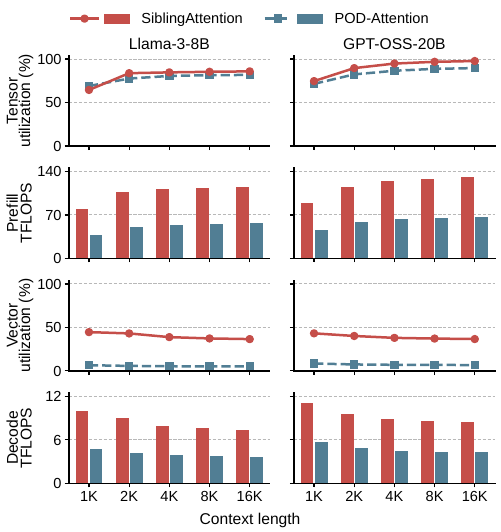}
  \caption{Compute unit utilization and effective attention throughput of \artname{} and \podattention{} on H20 across model attention settings and context lengths.}%
  \label{fig:eval-pd-utilization}
  \Description{Columns show \llmllama{3}{8} and GPT-OSS-20B for context lengths from 1K to 16K. From top to bottom, the rows show tensor utilization, prefill TFLOPS, vector utilization, and decode TFLOPS\@. Vector utilization ranges from 36.5 to 44.6 percent for SiblingAttention and from 5.0 to 8.4 percent for POD-Attention. SiblingAttention achieves higher prefill and decode throughput at every tested length for both models.}
\end{figure}

Results in Fig.~\ref{fig:eval-pd-utilization} show that across the tested hybrid batch configurations, \artname{} achieves up to $97.7$\% tensor unit utilization and $44.6$\% vector unit utilization, compared with $89.6$\% and $8.4$\% for \podattention{}, respectively. By maintaining high tensor unit utilization while substantially improving vector unit utilization, \artname{} achieves peak effective prefill and decode attention throughputs of $131.3$ and $11.1$ TFLOPS, respectively, compared with $67.2$ and $5.6$ TFLOPS for \podattention{}.

These results reveal the key source of \artname{}'s performance advantage. In \podattention, both attention phases compete for the tensor units while leaving the vector units underutilized. Moreover, the short decode query dimension leads to inefficient tensor computation despite relatively high tensor unit utilization. In contrast, \artname{} eliminates inter-phase tensor unit contention and enables effective utilization of both types of compute units through tensor-vector specialization. This specialized compute mapping improves the effective arithmetic throughput of both phases, translating intra-SM concurrency into effective prefill-decode attention parallelism.

\subsection{Ablation Study}%
\label{sec:eval-ablation}

\begin{figure}[t]
  \centering
  \includegraphics[width=\columnwidth]{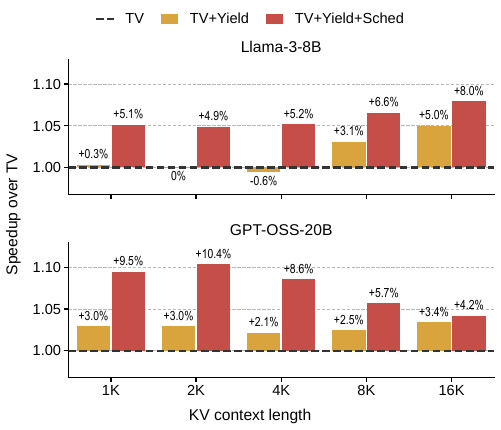}
  \caption{Performance ablation of the proposed decode softmax yielding (\texttt{TV+Yield}) and adaptive work-tile scheduling (\texttt{TV+Yield+Sched}) techniques on H20 across model attention settings and context lengths. Speedups and percentage performance gains are relative to the \texttt{TV} baseline.}%
  \label{fig:eval-ablation}
  \Description{Stacked panels show the speedups of TV+Yield and TV+Yield+Sched over TV for \llmllama{3}{8} and GPT-OSS-20B at five KV context lengths from 1K to 16K. The dashed horizontal line is onefold speedup.}
\end{figure}

Results in Fig.~\ref{fig:eval-ablation} show that the complete \artname{} implementation outperforms \texttt{TV} across all hybrid batch configurations, achieving geometric performance gains of $5.9$\% and $7.6$\% under the attention settings of \llmllama{3}{8} and \llmgptoss{20}, respectively.

We make the following observations:
(1) \textbf{Decode softmax yielding}. \texttt{TV+Yield} achieves modest geometric mean performance gains of $1.5$\% and $2.8$\% over \texttt{TV} under the two model attention settings, respectively. The limited benefits are consistent with the relatively small prefill workload in these configurations. A supplementary experiment with a heavier prefill workload shows that, under the attention settings of \llmllama{3}{8} with $C=1024$, $N=8$, and $L=16384$, decode softmax yielding improves throughput by $7.7$\% and raises tensor unit activity from $20.5$\% to $22.0$\% of sustained peak, demonstrating its effectiveness in mitigating interference with the prefill attention computation.
(2) \textbf{Adaptive work-tile scheduling}. \texttt{TV+Yield+Sched} consistently outperforms \texttt{TV+Yield} in the tested configurations, with additional geometric mean performance gains of $4.3$\% and $4.7$\%, respectively. Under the tested decode-heavy workloads, adaptive scheduling increases decode concurrency after prefill work is exhausted, improving memory bandwidth utilization and shortening the decode tail. At a 2K context length, fixed-layout profiling shows that adaptive scheduling increases DRAM throughput from $86.3$\% to $90.8$\% and from $66.8$\% to $72.7$\% of sustained peak under the two model attention settings, respectively, underscoring the effectiveness of the proposed adaptive scheduling mechanism.

\subsection{End-to-End LLM Serving Performance}
\label{sec:eval-vllm-e2e}

Results in Table~\ref{tab:eval-vllm-e2e} show that \artname{} consistently achieves the highest output token throughput and lowest P95 serving latency across all four model-trace combinations. Compared to \podattention{}, \artname{} improves output token throughput by $7.2$--$15.4$\%, with a geometric mean improvement of $10.9$\%, while reducing P95 TTFT by $13.1$--$27.7$\% and P95 TPOT by $6.8$--$12.8$\%. \artname{} also outperforms both serial baselines, achieving geometric mean throughput improvements of $3.7$\% over FlashAttention-3 and $3.2$\% over FlashInfer, with consistently lower P95 TTFT and TPOT.

\begin{table}[!ht]
  \centering
  \caption{End-to-end serving performance comparison}%
  \label{tab:eval-vllm-e2e}
  \footnotesize
  \setlength{\tabcolsep}{1.5pt}
  \begin{tabular*}{\columnwidth}{@{\extracolsep{\fill}}lrrrrrr@{}}
    \toprule
    Hybrid batch & \multicolumn{2}{c}{TPS $\uparrow$} & \multicolumn{2}{c}{P95 TTFT $\downarrow$} & \multicolumn{2}{c}{P95 TPOT $\downarrow$} \\
    \cmidrule(lr){2-3}\cmidrule(lr){4-5}\cmidrule(l){6-7}
    attention backend & tok/s & Change & s & Change & ms & Change \\
    \midrule
    \multicolumn{7}{@{}l}{\textbf{\llmllama{3}{8}}\enspace/\enspace{}arXiv Summarization} \\
    FlashAttention-3 & 170.85 & 0.0\% & 33.12 & 0.0\% & 59.25 & 0.0\% \\
    FlashInfer & 173.72 & +1.7\% & 31.32 & \textminus{}5.4\% & 56.86 & \textminus{}4.0\% \\
    \podattention{} & 163.09 & \textminus{}4.5\% & 39.25 & +18.5\% & 62.12 & +4.8\% \\
    \artname{} & \textbf{179.46} & \textbf{+5.0\%} & \textbf{28.86} & \textbf{\textminus{}12.9\%} & \textbf{54.68} & \textbf{\textminus{}7.7\%} \\
    \addlinespace
    \multicolumn{7}{@{}l}{\textbf{\llmllama{3}{8}}\enspace/\enspace{}Mooncake Tool and Agent} \\
    FlashAttention-3 & 147.17 & 0.0\% & 52.92 & 0.0\% & 131.77 & 0.0\% \\
    FlashInfer & 150.64 & +2.4\% & 51.42 & \textminus{}2.8\% & 118.87 & \textminus{}9.8\% \\
    \podattention{} & 134.80 & \textminus{}8.4\% & 59.10 & +11.7\% & 133.21 & +1.1\% \\
    \artname{} & \textbf{155.52} & \textbf{+5.7\%} & \textbf{49.23} & \textbf{\textminus{}7.0\%} & \textbf{116.10} & \textbf{\textminus{}11.9\%} \\
    \midrule
    \multicolumn{7}{@{}l}{\textbf{\llmgptoss{20}}\enspace/\enspace{}arXiv Summarization} \\
    FlashAttention-3 & 265.89 & 0.0\% & 11.09 & 0.0\% & 36.59 & 0.0\% \\
    FlashInfer & 261.75 & \textminus{}1.6\% & 11.20 & +1.0\% & 36.48 & \textminus{}0.3\% \\
    \podattention{} & 251.99 & \textminus{}5.2\% & 13.97 & +26.0\% & 38.61 & +5.5\% \\
    \artname{} & \textbf{270.01} & \textbf{+1.5\%} & \textbf{10.10} & \textbf{\textminus{}9.0\%} & \textbf{35.57} & \textbf{\textminus{}2.8\%} \\
    \addlinespace
    \multicolumn{7}{@{}l}{\textbf{\llmgptoss{20}}\enspace/\enspace{}Mooncake Tool and Agent} \\
    FlashAttention-3 & 238.41 & 0.0\% & 31.33 & 0.0\% & 78.56 & 0.0\% \\
    FlashInfer & 237.14 & \textminus{}0.5\% & 31.44 & +0.4\% & 76.92 & \textminus{}2.1\% \\
    \podattention{} & 220.29 & \textminus{}7.6\% & 34.78 & +11.0\% & 80.12 & +2.0\% \\
    \artname{} & \textbf{244.93} & \textbf{+2.7\%} & \textbf{30.23} & \textbf{\textminus{}3.5\%} & \textbf{74.69} & \textbf{\textminus{}4.9\%} \\
    \bottomrule
  \end{tabular*}
  \Description{Four model and trace groups compare four hybrid batch attention backends. Columns pair each absolute metric with its signed percentage change from FlashAttention-3. SiblingAttention has the highest throughput and the lowest P95 TTFT and TPOT in all four groups.}
\end{table}

The end-to-end performance gains are smaller than the kernel-level gains, as \artname{} accelerates only hybrid batch attention, leaving other model computations and attention in non-hybrid batches unchanged. Notably, the improvements in P95 TTFT are more pronounced than those in TPS, as faster hybrid batch execution accelerates prefill processing and can further alleviate request queuing delays under heavy serving workloads. These results demonstrate that the effective prefill-decode attention parallelism achieved by \artname{} translates into practical serving performance improvements, simultaneously enhancing throughput and reducing service latency.

\subsection{Numerical Accuracy}%
\label{sec:eval-accuracy-results}

\begin{figure}[t]
  \centering
  \includegraphics[width=\columnwidth]{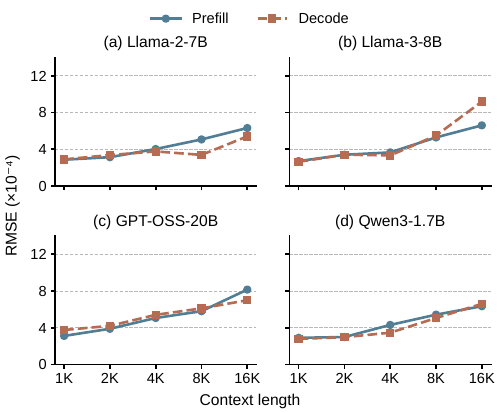}
  \caption{Prefill and decode output RMSE for \artname{} relative to FlashAttention-3 on H20 across model attention settings and context lengths.}%
  \label{fig:eval-synth-precision}
  \Description{Four panels show prefill and decode RMSE from 1K to 16K context tokens for \llmllama{2}{7}, \llmllama{3}{8}, GPT-OSS-20B, and Qwen3{-}1.7B on a common vertical scale. Solid circles denote prefill and dashed squares denote decode. The highest point is at 16K in the \llmllama{3}{8} decode series.}
\end{figure}

Results in Fig.~\ref{fig:eval-synth-precision} show that under all four model attention settings, the RMSE of both prefill and decode attention exhibits a gradual increase with context length, reflecting the accumulation of rounding errors in reduced-precision arithmetic as more KV tiles are processed. Nevertheless, all RMSE values remain on the order of $10^{-4}$ across the tested context lengths from 1K to 16K, with a maximum of $9.18\times10^{-4}$. These deviations are of the same order of magnitude as the numerical errors reported for existing FP16 attention implementations in FlashAttention-3~\cite{flashattention-3} under the same input distribution, though the reference implementations differ.

The reduced-precision accumulation technique is crucial for reducing \artname{}'s register footprint and improving warpgroup residency under the limited register capacity of Hopper SMs. On newer architectures such as Blackwell, tensor memory (TMEM) allows prefill attention GEMM accumulators to reside outside the register file~\cite{flashattention-4}, potentially alleviating register pressure and making FP32 accumulation feasible without compromising warpgroup residency. We leave the exploration of this opportunity to future work.

%% file: tex/6_related.tex
\section{Related Work}

\paragraph{Prefill and decode scheduling.}
Orca introduces iteration-level scheduling and selective batching~\cite{orca}, while Sarathi-Serve splits prefills into chunks that can be batched with ongoing decodes~\cite{sarathi-serve}. Splitwise and DistServe instead place the two phases on separate devices to manage their resources independently~\cite{splitwise,distserve}. NanoFlow overlaps operators from different nano-batches on the same GPU~\cite{nanoflow}. DuetServe dynamically partitions SMs within a GPU to isolate prefill and decode~\cite{duetserve}, while ConfluxServe uses separate SM partitions to overlap attention paths with different degrees of sequence parallelism~\cite{confluxserve}. Unlike these serving-level approaches, \artname{} targets intra-SM attention execution within a hybrid batch.

\paragraph{Attention kernels.}
FlashAttention reduces off-chip memory traffic through tiling~\cite{flashattention-1}, and FlashAttention-2 improves GPU utilization by repartitioning work across thread blocks and warps~\cite{flashattention-2}. Flash-Decoding and LeanAttention split the KV sequence to expose more parallelism during decode~\cite{flash-decoding,lean-attention}. FlashInfer adapts its compute mapping to the query tile size, using vector units for single-row query tiles and tensor units for larger ones~\cite{flashinfer}. It also supports FP16 accumulation for $QK^\top$ to improve GEMM throughput on certain GPUs~\cite{flashinfer-blog, ada-whitepaper}, whereas \artname{} employs FP16 GEMM accumulation to reduce register pressure and enable prefill-decode co-residency. \podattention{} co-locates specialized prefill and decode CTAs on the same SM, but both phases still use the tensor units for their GEMMs~\cite{pod-attention}. In contrast, \artname{} specializes warpgroups within a persistent CTA and executes decode attention on vector units, avoiding tensor unit contention.

\paragraph{GPU tensor-vector parallelism.}
ISPA manages on-chip resources to co-locate kernels that use different compute units~\cite{ispa}, while RT-GNN assigns sparse graph tiles to tensor or vector units based on tile sparsity~\cite{rt-gnn}. Within an attention computation, FlashAttention-3 overlaps GEMMs with softmax~\cite{flashattention-3}, and FlashAttention-T distributes online softmax across tensor and vector units~\cite{flashattention-t}. In contrast, \artname{} exploits tensor-vector parallelism across independent prefill and decode requests.

%% file: tex/7_conclusion.tex
\section{Conclusion and Future Work}

This paper presents \artname{}, an attention kernel that enables intra-SM prefill-decode parallelism for hybrid batches. By specializing warpgroups within each persistent CTA, \artname{} maps prefill GEMMs to tensor units and decode attention to vector units, avoiding inter-phase tensor unit contention. Decode softmax yielding further reduces vector unit interference, while asymmetric on-chip storage optimizations enable prefill-decode co-residency and adaptive work-tile scheduling mitigates workload imbalance. Experimental results on Hopper GPUs show that \artname{} achieves up to 2.07$\times$ mean speedup in prefill-decode attention, and further improves end-to-end serving throughput by up to $15.4$\% and reduces P95 TTFT by up to $27.7$\% over \podattention{}.

Future work could explore alternative compute mappings of attention operations to further reduce vector unit contention. During parallel prefill-decode attention execution, offloading selected prefill softmax operations to tensor units as explored in FlashAttention-T~\cite{flashattention-t}, or conditionally skipping output rescaling as in FlashAttention-4~\cite{flashattention-4}, may reduce prefill's demand for vector units. During the decode tail, adaptive work-tile scheduling allows prefill warpgroups to process remaining decode tiles, but the computation still runs entirely on vector units. Exploiting otherwise idle tensor units for selected decode operations may further improve prefill-decode parallelism efficiency.